%% file: root_cdc2026.tex
\documentclass[letterpaper, 10 pt, conference]{ieeeconf}  

\IEEEoverridecommandlockouts  
\input{deflatex1}
\usepackage{multirow}
\usepackage{amsmath,amsfonts}
\usepackage{amssymb}
\usepackage{kotex}
\usepackage{algorithmic}
\usepackage{algorithm}
\usepackage{array}
\usepackage[caption=false,font=normalsize,labelfont=sf,textfont=sf]{subfig}
\usepackage{textcomp}
\usepackage{stfloats}
\usepackage{url}
\usepackage{verbatim}
\usepackage{graphicx}
\usepackage{cite}
\usepackage{accents}
\usepackage{relsize}
\usepackage{xcolor}
\usepackage{fancyhdr}
\fancypagestyle{firstpage}{
  \fancyhf{}
  
  \fancyhead[C]{\footnotesize\color{gray} This manuscript was completed in October 2025.}
}
\usepackage{hyperref}
\title{\LARGE \bf
Deep State Space Model Predictive Control \\
for Quadrotor Trajectory Tracking
}

\author{KyungSoo Kim, Minseon Gwak, Hae Seong Lee, and PooGyeon Park
\thanks{This work was supported by the National Research Foundation of Korea(NRF) grant funded by the Korea government(MSIT) (RS-2025-16065922,RS-2025-00513307). 
(Corresponding author: PooGyeon Park)}
\thanks{KyungSoo Kim, Minseon Gwak, and PooGyeon Park are with Department of Electrical Engineering, POSTECH, Pohang, Gyeongbuk, 37673, Republic of Korea
		{\tt \{kyungsoo, minseon25, gotjd20, ppg\}@postech.ac.kr}}%
}

\begin{document}

\maketitle
\thispagestyle{firstpage} 
\pagestyle{empty}

\begin{abstract}
 State-space representations have been widely used to mathematically model the dynamics of systems. Embedding state-space modules within neural architectures, deep state space models (DSSMs), have demonstrated significant success in sequence modeling. Through the DSSM, in this paper, we propose a deep state space model predictive control (DSSMPC), a novel model predictive control (MPC) framework that provides full-state prediction and optimal control for a quadrotor, a complex dynamical system, along with detailed discussions with a control-theoretic perspective on DSSMs. The prediction model is trained exclusively on trajectory data obtained from a closed-loop control system without incorporating any prior physical knowledge. By formulating an optimization problem based on the prediction model, DSSMPC provides optimal control inputs while ensuring constraint satisfaction. To the best of our knowledge, this is the first attempt to integrate DSSMs with MPC, providing a data-driven approach to optimal control of complex systems. The overall Python-based implementation details are illustrated step-by-step. Finally, the DSSMPC is tested on the high-fidelity quadrotor simulator, \textit{RotorPy}, demonstrating the effectiveness of the proposed method in trajectory tracking tasks.
\end{abstract}

\section{Introduction}
 In general modeling of physical systems, the dynamics of a system is often expressed by ordinary differential equations (ODEs), such as the Euler-Lagrange equation, the Newton-Euler equation, and Gauss's principle of least constraint. In control systems, state-space representations are widely used to describe systems with dynamic behaviors. Built upon the assumption of an accurate state-space model (SSM) for the target plant, effective linear and nonlinear control methods have been established. However, for complex systems, it is often challenging to obtain accurate model equations using classical modeling approaches. Furthermore, even a well-constructed SSM may lead to degraded control performance over time, as physical or chemical transformations alter the system dynamics.
 
 In modern control theory, model predictive control (MPC) \cite{zhu2024mpc} methods have garnered increasing attention for online optimal control due to advancements in computational capabilities, which can handle a real-time optimization. However, one of the critical challenges in the MPC is the accumulation of prediction errors in a predictive step, which can ultimately result in control failure. To overcome this challenge, recent MPC strategies employ data-driven methods for end-to-end system identification and control \cite{coulson2019data, berberich2020data, salzmann2023real, saviolo2022physics}. In \cite{coulson2019data, berberich2020data}, subspace-based system identification methods have demonstrated effectiveness in modeling complex system behaviors under the persistency of excitation condition \cite{willems2005note}. In \cite{salzmann2023real, saviolo2022physics}, learning-based nonlinear MPC methods have been proposed, enabled by the computational advancements and increased data availability. In particular, the learning-based approach has significantly improved the modeling performance for nonlinear system behaviors by training a predictive model on system trajectory data. Based on a gradient descent optimization, the training parameters of the predictive model are iteratively adjusted to minimize the trajectory prediction error, thereby enhancing the tracking accuracy. Consequently, the learning-based nonlinear MPC framework incorporates the trained predictive model, which captures the plant dynamics.
   
Since the closed-loop trajectory datasets are obtained in the form of time series, various neural architectures have been employed, including multilayer perceptrons (MLPs) \cite{el2024real}, recurrent neural networks (RNNs) \cite{qraitem2020bridging}, and knowledge-based neural ordinary differential equations \cite{chee2022knode}. Notably, Saviolo \textit{et al} \cite{saviolo2022physics} demonstrated that incorporating historical information into model inference can significantly enhance tracking performance of quadrotor control systems, highlighting the need for effective memory mechanisms. Furthermore, these neural architectures offer limited interpretability relative to the structured modeling paradigms of control theory, and provide insufficient discussions on the history length of a past trajectory and system sensitivity. Thus, further research on integrating interpretable and effective memory mechanisms into learning-based MPC is needed to bridge the gap between expressive function approximation and structured system representation.

Recently, structured SSMs or deep SSMs (DSSMs) \cite{gu2021combining} have attracted massive attention for their superior performance, enabled by efficient modeling of long-term dependencies through linear SSMs. Using the linearity and convolution theorem, Gu \textit{et al} \cite{gu2021combining, gu2022parameterization} achieved a parallel frequency-domain inference for sequences, addressing the sequential processing bottleneck of RNNs. Smith \textit{et al} \cite{smith2022simplified} introduced a scan-based time-domain inference and irregular timescales across states for multi-input, multi-output SSMs. These models have been employed in various data modalities that can be represented as sequences, for tasks such as anomaly detection \cite{hemambaad} and forcasting \cite{zhou2022film}. More recently, DSSMs have been employed in reinforcement learning to construct world models that capture environmental dynamics \cite{krinner2025accelerating}. Despite advances in modeling and applied studies, research on applying DSSMs to control problems remains relatively unexplored. Furthermore, to the best of the authors' knowledge, the integration of DSSMs into MPC has not been explored.


Motivated by these observations, we propose a novel learning-based MPC framework, \textit{deep state space model predictive control (DSSMPC)}, for full-state prediction and optimal control using DSSMs. The main contributions of this work are summarized as follows: 
\begin{itemize}
    \item \textbf{DSSMPC framework:} We introduce DSSMPC, leveraging DSSMs for full-state prediction and optimal control without requiring prior physical knowledge or explicit system identification. 
    
    \item \textbf{Control-theoretic analysis:} We analyze DSSMs from a control-theoretic perspective, examining the influence of timescale, deep architecture, and sequence length on system performance.
    \item \textbf{Practical implementation and validation:} We provide a detailed Python-based implementation to enhance reproducibility, and validate DSSMPC in the high-fidelity quadrotor simulator \textit{RotorPy}, demonstrating enhanced trajectory tracking performance.
\end{itemize}





\section{Deep State Space Prediction Model}
In this section, we provide the basic concept of learning method of structured SSM based on S5 \cite{smith2022simplified} with the discussions in the view of control theory. Subsequently, an S5-based DSSM learning model to predict full-state information of control systems is introduced.

\subsection{S5: Simplified Structured SSM}
\begin{figure*}[t!]
    \centering 
    \includegraphics[width=0.99\textwidth]{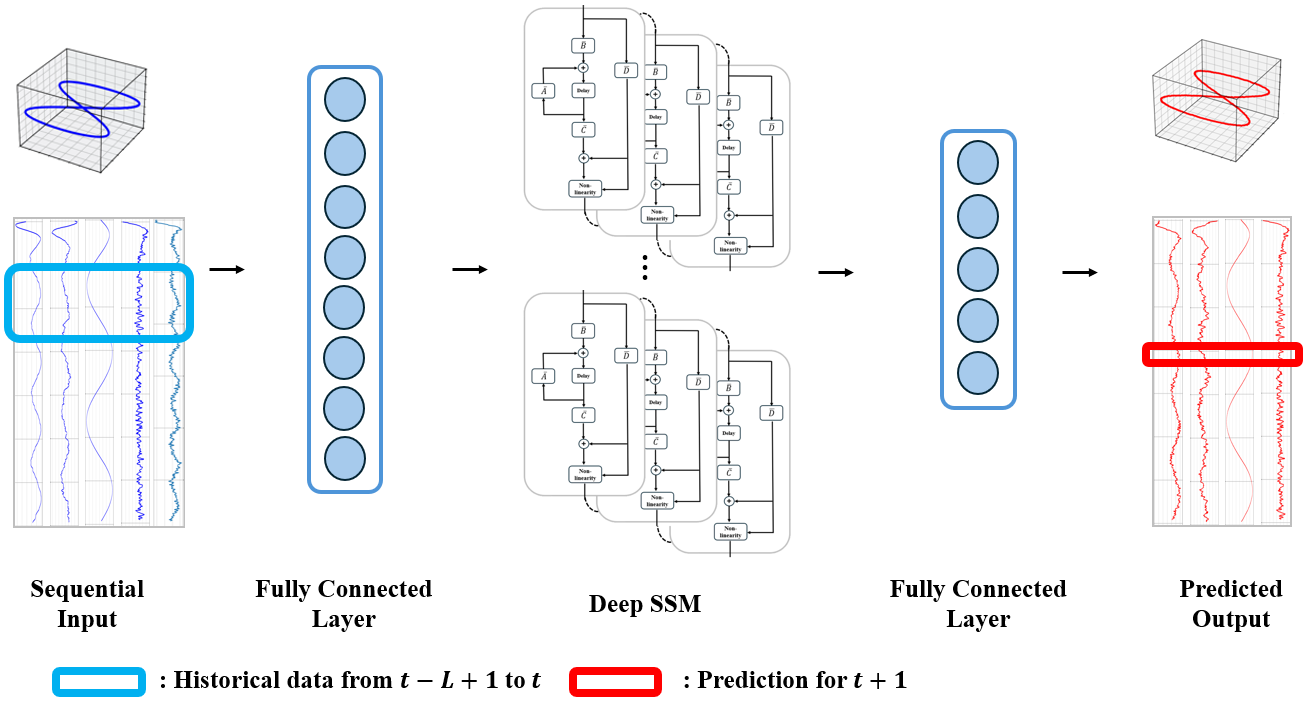}
    \caption{Dynamics-learning network based on DSSM. The closed-loop trajectory data of position, linear velocity, quaternion, angular velocity, and control input signals from time $t-L+1$ to $t$ are fed into the network to predict the full state (position, linear velocity, quaternion, and angular velocity signals) for time $t+1$.}
    \label{fig:architecture}
\end{figure*}

Given a state $x(t)\in\mathbb{C}^{n_x}$, an input signal $u(t)\in\mathbb{R}^{n_u}$, and an output signal $y(t)\in\mathbb{R}^{n_y}$, continuous-time linear SSMs in \cite{gu2021combining,smith2022simplified} are represented as follows:
\begin{align}
    \begin{array}{c}
        \dot x(t) = Ax(t) + Bu(u) \\
        y(t) = Cx(t) + Du(t)    
    \end{array}, \label{CT_dynamics}
\end{align}
where $A,B,C$ and $D$ are system, input, output, and feedthrough matrices parameterized in the
complex domain with appropriate dimensions. For learning the dynamics to be feasible, the discretized SSM is adopted with a discretization method, such as the zero-order hold method, with a timescale $\Delta \in \mathbb{R}_{+}$. 
\begin{align}
    \begin{array}{c}
        x_{t+1} = \bar Ax_t + \bar Bu_t \\
        \quad y_t = \bar Cx_t + \bar Du_t    
    \end{array}, \label{DT_dynamics}
\end{align}
where the transformation of the learnable parameter $\bar A$ into a diagonal matrix is performed through matrix conjugation.  Furthermore, under the constraint $n_{io}=n_u=n_y$, the diagonal structure of $\bar D$ is imposed. The timescale parameter $\Delta$, defined in the positive real space of dimension $n_x$, is introduced to capture multiple timescales inherent in the data. Consequently, in the SSMs \eqref{DT_dynamics}, the training parameters are as follows: $\mathsf{diag}(\bar A)\in\mathbb{C}^{n_x}$, $\bar B \in\mathbb{C}^{n_x\times n_{io}}$, $\bar C  \in\mathbb{C}^{n_{io}\times n_x}$, $\mathsf{diag}(\bar D) \in\mathbb{R}^{n_{io}}$, and $\Delta\in \mathbb{R}^{n_{x}}_{+}$ with a structured initialization (see Appendix B in \cite{smith2022simplified}). To address nonlinear behaviors, a nonlinear activation function $\sigma(\cdot)$ is incorporated at the output stage of the SSM:
\begin{align} 
    \tilde y_t = \sigma(y_t) + u_t.    \label{DT_dynamics_2}
\end{align}
The resulting DSSM is constructed as a sequence of structured SSM layers by combining \eqref{DT_dynamics} and \eqref{DT_dynamics_2}, as illustrated in Fig. \ref{fig:architecture}.

Structured SSM approaches have demonstrated superior performance across various tasks, including regression, long-range sequence modeling \cite{tay2020long}, and speech command classification \cite{warden2018speech}. While previous studies have explored the motivations behind their success, discussions from a control-theoretic perspective have been largely absent. Along with the recent paper \cite{alonso2024state}, we aim to bridge this gap by examining the learning strategies employed in structured SSMs and their potential implications in the control perspective as follows. 

\textit{Timescales.}
The timescale, determined by the sampling frequency used to observe the system's behavior, is a fixed parameter for discretizing a continuous system. However, this does not imply that the timescale $\Delta$ should be set as the sampling period due to the difference between control theory and structured SSMs in state meaning. In control systems, the state represents an internal \textit{memory} of the dynamical system for the input/output behavior of the system, and has a physical meaning. In structured SSMs, the timescale is a learned parameter that does not necessarily match the data's sampling period but instead modulates the system’s evolution rate \cite{gu2022train}. This learned timescale affects how long information is retained and how quickly the latent state changes. Unlike control systems, the latent state in structured SSMs is an abstract representation that is optimized through learning to capture dependencies in the data. 

\textit{Deep Architecture.} 
The Wiener system has been widely utilized for system identification, including applications in chaotic systems \cite{chen1997identifying} and nonlinear biological systems \cite{hunter1986identification}, due to its ability to effectively capture nonlinear characteristics. The DSSMs can be regarded as a generalized Wiener system \cite{wills2012generalised}, comprising multiple Wiener models connected in series \cite{bonassi2024structured}. Consequently, a DSSM provides an effective representation of chaotic systems \cite{wang2024state}. On the other hand, the required depth of the model is largely dependent on task complexity, with more challenging tasks necessitating deeper architectures with additional layers. While increasing the number of parameters enhances the model’s expressivity, it inevitably introduces issues such as redundancy and inefficiency. To determine an appropriate SSM state dimension $n_x$, \cite{gwak2024layer} proposed an $H_{\infty}$ norm-based state pruning to optimize an over-parameterized SSM with large state dimension.


\textit{Sequence Length.}
In sequence-based prediction models, the input sequence length determines how much historical information is incorporated at each step, directly influencing prediction accuracy and control performance. While long sequences can be advantageous for open-loop dynamics learning by capturing extended temporal dependencies, in closed-loop control systems excessively long histories often degrade prediction quality, as outdated data may no longer reflect the feedback-modulated trajectory. Thus, the sequence length $L$ must be carefully selected to balance contextual richness and relevance, and can be heuristically tuned based on the observation sampling rate or the sensitivity\footnote{Sensitivity quantifies the susceptibility of the system output/state to variations in the input; higher sensitivity implies greater output/state fluctuations.} of the system dynamics.
Our experiments highlight that the choice of $L$ substantially impacts closed-loop prediction accuracy, suggesting that future research, such as principled analyses linking system sensitivity and sequence length in quadrotor dynamics \cite{srour2024experimental}, could establish systematic guidelines for optimizing $L$ in data-driven control frameworks.

\subsection{Learning Model}
 We present a learning-based approach for modeling control system dynamics based on the DSSM. Given historical trajectory data of states and inputs with a sequence length of $L$, the future system state is predicted as follows:
 \begin{align}
    x_{t+1} = f_{D\!S\!S\!M}(x_{t-L+1:t},u_{t-L+1:t}),
     \label{learning_dynamics} 
 \end{align}
where $f_{D\!S\!S\!M}$ represents the learning model based on a DSSM, and $x_{t-L+1:t}, u_{t-L+1:t}$ denote the state and input historical data for a sequence of length $L$.
Notably, $f_{\text{DSSM}}$ incorporates not only the rigid-body quadrotor dynamics but also aerodynamic wrenches such as parasitic drag, rotor drag, and blade flapping effects, as observed in the Crazyflie platform \cite{giernacki2017crazyflie}. In other words, both the nominal rigid-body dynamics and the environment-dependent aerodynamic effects are jointly modeled within a unified framework.
The architecture consists of a fully connected front-end layer, which encodes the sequential input into a feature representation of dimension $n_u$. The DSSM then extracts dynamic features by leveraging past state observations and control inputs to estimate latent state representations. A fully connected front-end layer encodes the sequential input into a feature representation of dimension $n_u$. Then, the DSSM extracts dynamic features by leveraging past state observations and control inputs to estimate latent state representations. This enables the model to capture temporal dependencies and nonlinear characteristics of the system. Finally, another fully connected layer maps the latent state representation back to the predicted system state, ensuring that the extracted features translate into physically meaningful state variables.
 
To learn the quadrotor dynamics \cite{folk2023rotorpy}, the sequential input in \eqref{learning_dynamics} includes the position ($x,y,z$), linear velocity ($\dot x,\dot y,\dot z$), quaternion ($q_w,q_x,q_y,q_z$), angular velocity ($w_x,w_y,w_z$), and motor input torque ($\tau_1,\tau_2,\tau_3,\tau_4$) obtained from a closed-loop trajectory over the past $L$ timesteps. The predicted output $x_{t+1}$ in \eqref{learning_dynamics} is then obtained through the learned function $f_{D\!S\!S\!M}$. 

The loss function $\mathcal{L}$ for training the prediction model is defined as the mean squared error (MSE) between the predicted output and the true system state as follows:
\begin{align}
    \mathcal{L} \!=\! \frac{1}{B\!\cdot \!H} \!\sum_{i=1}^{B}\!\sum_{j=1}^{H} (f(x_{j,t}^{i},\!u_{j,t}^i) \!-\! f_{\!D\!S\!S\!M}(x^i_{j,t\text{--}L\!+\!1:t},\!u^i_{j,t\text{--}L\!+\!1:t}) )^2,
    \label{loss}
\end{align}
where $B$ is a batch size in training, $H$ is the dimensionality of the predicted system state vector, and $f(x_t,\!u_t)$ is the label data. 



\section{Deep State Space Model Predictive Control}
 Based on the MPC framework and the DSSM, the deep state space model predictive control (DSSMPC) scheme is introduced in this section.

\subsection{MPC}
 The MPC framework can be formulated as the following finite-horizon constrained optimization problem:
\begin{align}
\begin{array}{c}
    \min\limits_{z} \mathlarger{\sum}\limits_{i=0}^{N} J_i(z,p) \\
    \text{subject to~~~~} x_{i+1} = f_i(x_i,u_i),~\forall i\in [0,N\!-\!1],\\  
     \qquad\qquad g(x_i,u_i)\leq 0,\qquad\forall i\in [0,N],
\end{array} \label{MPC}
\end{align}
where $J_{i}(z)$ denotes the stage cost at time step $i$, parameterized by $p$, with decision variable $z$ over the horizon $N$ steps. The constraints in \eqref{MPC} encompass both model constraints and state/input constraints. The decision variable $z$ may correspond to the control input alone or both the state and control input. The model constraint is formulated based on a predictive architecture. Additionally, physical constraints, such as input saturation and spatial limitations, are incorporated into the constraint function $g(x_i,u_i)$. 
 
\subsection{DSSMPC}
 The DSSMPC framework maintains the finite-horizon constrained optimization structure of MPC while substituting the system model with a DSSM $f_{D\!S\!S\!M}$ in \eqref{learning_dynamics}:
\begin{align}
    \begin{array}{l}
        \min\limits_{u_0,...,u_{N\!-\!1} }  
        \mathlarger{\sum}\limits_{i=1}^{N} ||x_i-x_{ref,i}||_{W_x} \!+\! \mathlarger{\sum}\limits_{i=0}^{N-1} || u_i-u_{ref,i} ||_{W_u}  \\
        \text{subject to} \qquad\qquad\qquad\qquad\qquad\qquad\qquad\qquad\qquad\qquad\qquad\qquad \\
        \left\{\begin{array}{cr}
        x_{i+1} = f_{D\!S\!S\!M}(x_{i-L+1:i},u_{i-L+1:i}),& \forall i\in [0,N\!-\!1],\\  
        x_0 = x_{init},&\\     
        g_x(x_i) \leq 0, & \forall i\in [0,N],\\
        g_u(u_j) \leq 0,&  \forall j\in [0,N\!-\! 1],
        \end{array}\right.
    \end{array} \label{DSSMPC}
\end{align}
where $||z||_W$ represents the quadratic form $z^TWz$ for a positive weight matrix $W$; $x_{ref},~ u_{ref}$ and $x_{init}$ are the references and initial state, respectively; $g_x(x_i)$ and $g_u(u_j)$ denote the state and input constraints, such as spatial limitations and input saturation. The optimization problem \eqref{DSSMPC} is solved using an interior point method.


\section{Experiment with Quadrotor Simulator}
 The verification of the proposed framework is conducted in the high-fidelity simulator \textit{RotorPy} \cite{folk2023rotorpy}, a Python-based quadrotor environment. The elaborate environment involves simulations of a 6-DoF quadrotor robot with spatial obstacles, actuator noise and saturation, and wind effect considering aerodynamics and motor dynamics. The objective of this experiment is to assess the effectiveness of DSSMPC in enabling the quadrotor to track a reference trajectory in \textit{RotorPy}.

\begin{figure}[t!] 
    \includegraphics[width=1\linewidth]{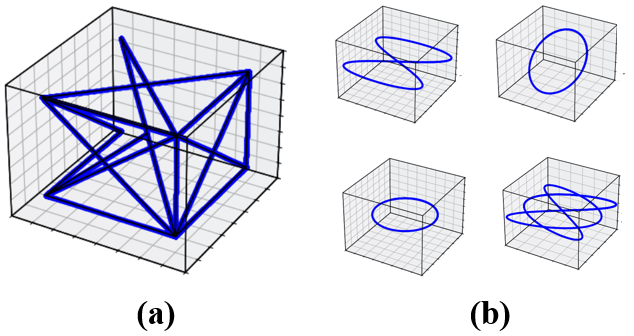}
    \caption{The quadrotor flight trajectories. (a) A cube vertex hopping trajectory. (b) Circular, lemniscate, and Lissajous trajectories.}
    \label{fig:traj}
\end{figure}
\subsection{Dataset} 
To construct the training, validation, and test datasets, trajectories were generated at a sampling frequency of 100 Hz using the quadrotor system with a PID tracking controller provided in \textit{Rotorpy}. The influence of wind was not considered in this experiment. 

Given the sequence-to-sequence nature of DSSMs, it is crucial that the dataset sufficiently captures the dynamic characteristics of the quadrotor. To this end, diverse trajectory patterns were generated, as shown in Fig. \ref{fig:traj}, including:
\begin{itemize}
    \item A 120-second cube vertex hopping trajectory, where the quadrotor randomly navigates between cube vertices to capture sharp-turn dynamics.
    \item 180-second circular, lemniscate, and Lissajous trajectories in both $xy$-plane and $xyz$-space, with varied velocity profiles and positional offsets to increase diversity.
\end{itemize}

To mitigate biased learning due to varying trajectory properties, the training data was normalized on a per-dimension basis. Validation and test datasets were then normalized using the mean and standard deviation derived from the training set. The test dataset was selected as a lemniscate trajectory that was not included in the training data, enabling an unbiased evaluation of the model's generalization performance.

\subsection{Implementation} 
\begin{figure}[t!] 
    \includegraphics[width=1\linewidth]{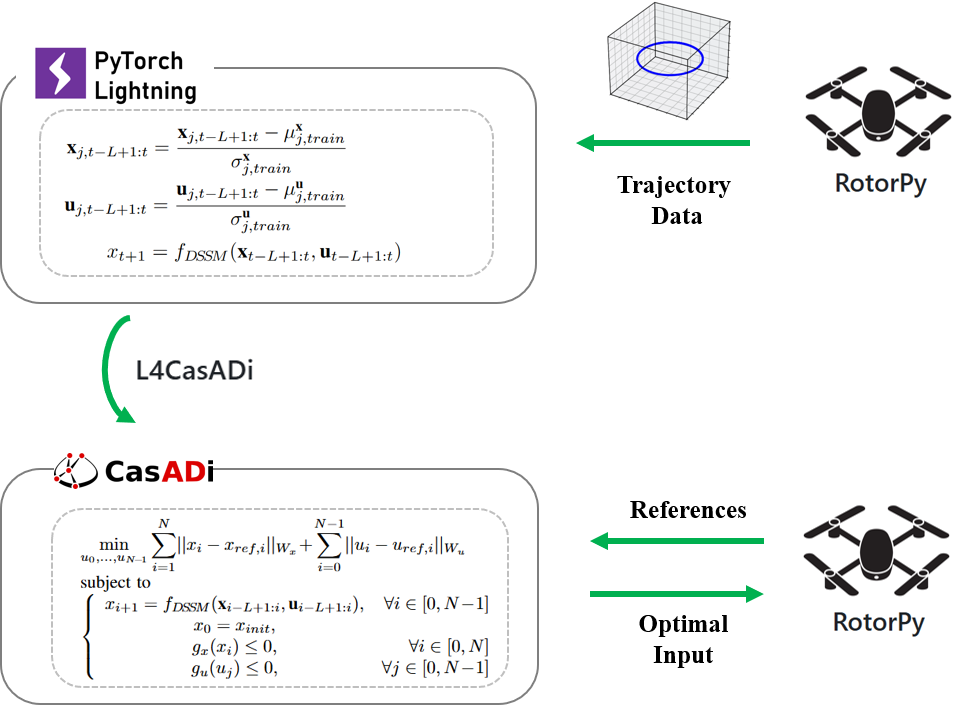}
    \caption{Python-based implementation framework of the DSSMPC.}
    \label{fig:implement}
\end{figure}

The original implementation of S5 was developed in JAX \cite{jax2018github}, a Python library designed for accelerated array computing. To establish a unified framework integrating both model training and control optimization, we converted this implementation from JAX to PyTorch \cite{paszke2019pytorch}. To ensure compatibility between the learning model \eqref{learning_dynamics} and the optimization problem \eqref{DSSMPC}, L4CasADi \cite{salzmann2024learning} is employed to transform the DSSMs developed using PyTorch into a format compatible with CasADi \cite{andersson2019casadi}. Finally, we implemented a Python-based framework for model training and control optimization, as illustrated in Fig. \ref{fig:implement}. As a preprocessing step for optimization, the input sequences to $f_{D\!S\!S\!M}$ in \eqref{DSSMPC} are normalized at each prediction step $i$ using the mean and standard deviation computed from the training data.

The encoder and decoder in the learned dynamics architecture consist of fully connected layers and pooling layers. The model is trained using the Adam optimizer, with the activation function $\sigma(\cdot)$ in \eqref{DT_dynamics_2} chosen as the Gaussian error linear unit (GELU). Additionally, batch normalization is applied, and a dropout rate of 0.2 is incorporated within each structured SSM layer for generalization. The training process is conducted over 100 epochs with the batch size $B=32$, and the learned dynamics $f_{D\!S\!S\!M}$ is selected based on the best validation performance.

We considered $\bar A$, $\bar B$, and $\bar C$ in the real space, as L4CasADi supports only real-valued operations. Additionally, empirical observations suggest that fully real-valued SSMs perform effectively, and potentially even outperform their complex-valued counterparts \cite{gu2023mamba}. The timescale $\Delta$ is initially defined within the range  $[10^{-3},10^{-1}]$. To solve the optimization problem \eqref{DSSMPC}, a multifrontal massively parallel sparse direct solver is employed, utilizing a sparse barrier method with a tolerance of $10^{-4}$. 
The weight matices $W_x$ and $W_u$ is considered as $\mathsf{diag}(\omega_{pos}\cdot I_3,I_{10})$ and $\mathsf{diag}(\omega_{u}\cdot I_4)$ with $\omega_{pos}=10^{3}$ and $\omega_{u}=10^{-1}$. The prediction horizon $N$ is set to 10 for real-time computation. The actuator noise is considered, where a normal distribution noise with a magnitude of 100 is added to the input applied to the motor, and the allowable input range is $[0,2500]$. For comparison of model parameters, various values of $n_x$, $n_{io}$, $L$, and the number of layers $N_{S\!S\!M}$ are used in the prediction tests. The dimensions of the state and input-output variables in the SSMs are assumed to be the same. As a baseline for comparison, we adopt the predictive network architecture introduced in \cite{saviolo2022physics}, which comprises $N_{T\!C\!N} $ layers of a temporal convolutional network (TCN) with kernel size $\mathcal{K}_{\text{conv}}$, followed by $N_{T\!C\!N} $ layers of a MLP.

\begin{table}[t!]
    \centering
    \caption{Prediction results of DSSMs.}
    \begin{tabular}{c|ccc|ccc}
        \hline
        \multirow{2}{*}{Model} \!\!&\!\! \multirow{2}{*}{$N_{T\!C\!N} $}\!\!\!\!\!\! &\!\! \multirow{2}{*}{$\mathcal{K}_{\text{conv}}$}  \!\!\!\!\!\!& \multirow{2}{*}{$L$} & Model  & \multicolumn{2}{c}{RMSE}    \\  \cline{6-7}
        &&\!\!\!\!\!\!&&Capacity&Position[m]& Full State \\\hline\hline        
        TCN$_{\text{A}}$\!\!&\!\!4 \!\!\!\!\!\!&\!\! 3\!\!\! \!\!\!& 8   & 18.4 K&\textbf{8.08e-02} & \textbf{7.94e-02} \\ \hline
        TCN$_{\text{B}}$\!\!&\!\!4 \!\!\!\!\!\!&\!\! 3\!\!\! \!\!\!& 32  & 18.4 K&1.12e-01 & 1.61e-01 \\ \hline
        TCN$_{\text{C}}$\!\!&\!\!4 \!\!\!\!\!\!&\!\! 3\!\!\! \!\!\!& 64  & 18.4 K&1.14e-01 & 1.62e-01 \\ \hline  \hline  
        \multirow{2}{*}{Model} \!\!&\!\! \multirow{2}{*}{$N_{S\!S\!M} $}\!\!\!\!\!\! &\!\! \multirow{2}{*}{$n_x$,$n_{io}$}  \!\!\!\!\!\!& \multirow{2}{*}{$L$} & Model  & \multicolumn{2}{c}{RMSE}    \\  \cline{6-7}
        &&\!\!\!\!\!\!&&Capacity&Position[m]& Full State \\\hline\hline
        DSSM$_{\text{A}}$\!\!&\!\!2 \!\!\!\!\!\!&\!\! 32\!\!\! \!\!\!& 8  & 9.6 K &4.12e-02 & 5.28e-02 \\ \hline
        DSSM$_{\text{B}}$\!\!&\!\!4 \!\!\!\!\!\!&\!\! 32\!\!\! \!\!\!& 8  & 18.2 K&1.74e-02 & 2.92e-02 \\ \hline
        DSSM$_{\text{C}}$\!\!&\!\!6 \!\!\!\!\!\!&\!\! 32\!\!\! \!\!\!& 8  & 26.8 K&\textbf{1.19e-02} & 2.74e-02 \\ \hline
        DSSM$_{\text{D}}$\!\!&\!\!4 \!\!\!\!\!\!&\!\! 16\!\!\! \!\!\!& 8  &  5.0 K&2.43e-02 & 4.69e-02 \\ \hline
        DSSM$_{\text{E}}$\!\!&\!\!4 \!\!\!\!\!\!&\!\! 64\!\!\!\!\!\! & 8  & 69.2 K&2.03e-02 & 2.98e-02 \\ \hline
        DSSM$_{\text{F}}$\!\!&\!\!4 \!\!\!\!\!\!&\!\! 32\!\!\!\!\!\! & 32 & 18.2 K&1.81e-02 & \textbf{2.68e-02} \\ \hline
        DSSM$_{\text{G}}$\!\!&\!\!4 \!\!\!\!\!\!&\!\! 32\!\!\!\!\!\! & 64 & 18.2 K&1.86e-02 & 3.59e-02 \\ \hline
    \end{tabular} 
    \label{tab:prediction}
\end{table}

\subsection{Result} 
The prediction performance of the proposed model for a two-dimensional lemniscate trajectory is presented in Table \ref{tab:prediction}. The root mean square error (RMSE) is employed as the evaluation metric for the state prediction. In this analysis, various cases are considered to examine the impact of the parameters $N_{S\!S\!M}$, $n_x$, $n_{io}$, and $L$ of the DSSM.
\begin{itemize}
  \item DSSM$_{\text{A}}$, DSSM$_{\text{B}}$, DSSM$_{\text{C}}$: Depth of the network
  \item DSSM$_{\text{B}}$, DSSM$_{\text{D}}$, DSSM$_{\text{E}}$: Width of the network
  \item DSSM$_{\text{B}}$, DSSM$_{\text{F}}$, DSSM$_{\text{G}}$: Sequential length 
\end{itemize}

Table \ref{tab:prediction} presents the prediction performance of the proposed DSSM compared to a baseline TCN-based model under various configurations. It is evident that the DSSM consistently outperforms the TCN model in terms of both position and full-state RMSE when evaluated at comparable model capacities. Specifically, DSSM$_{\text{B}}$ achieves substantially lower error than TCN$_{\text{A}}$, despite similar parameter counts, indicating the effectiveness of the DSSM architecture in capturing system dynamics. Notably, the inference time of all configurations is below 2 ms, which guarantees suitability for real-time control.

Moreover, the effect of network depth within the DSSM is highlighted by comparing Cases A, B, and C. As the number of SSM layers increases, the prediction accuracy improves, reflecting enhanced representational capacity with deeper models. This trend, however, shows diminishing returns at higher depths, as seen in DSSM$_{\text{C}}$.

The impact of network width is further investigated through Cases B, D, and E. When the width is reduced (Case D), the model capacity decreases significantly, resulting in notable degradation in RMSE. Conversely, increasing the width excessively (Case E) does not yield further improvements and may even slightly impair generalization, possibly due to overfitting. These observations underscore the importance of selecting an appropriate network width to balance expressiveness and generalization.

The influence of the temporal length $L$ is examined by comparing DSSM$_{\text{B}}$, DSSM$_{\text{F}}$, and DSSM$_{\text{G}}$. An increase in the sequence length $L$ from 8 to 32, as observed in DSSM$_{\text{F}}$, enhances full-state prediction performance by enabling the model to capture richer temporal dependencies. However, further extending $L$ to 64 in DSSM$_{\text{G}}$ results in degraded performance, indicating that excessively long input sequences may introduce redundancy or less informative features, thereby impeding the learning process, as discussed in \textit{Sequence Length} part. This trend is also reflected in the performance degradation of the TCN model.

\begin{figure}[t!] 
    \includegraphics[width=1\linewidth]{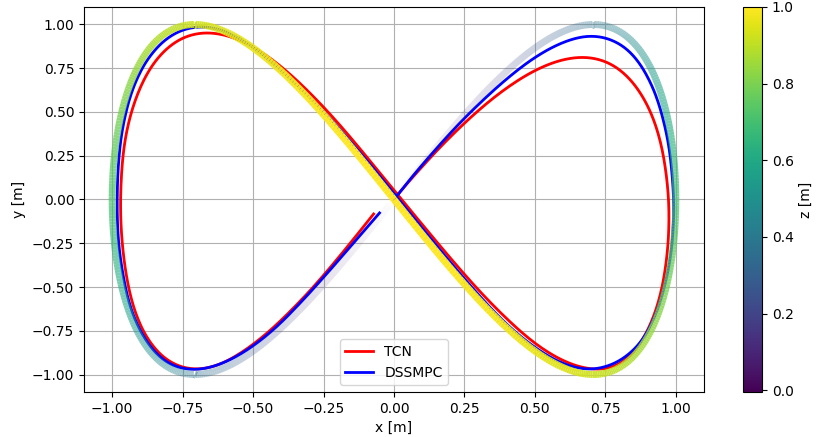}
    \caption{When the quadrotor is tracking the 3D lemniscate trajectory $r_1(t)$ (line using a colormap), quadrotor trajectory tracking control results based on TCN$_{\text{A}}$ (red) and DSSMPC$_{\text{C}}$ (blue) are illustrated.}
    \label{fig:sim}
\end{figure} 

 To validate the tracking performance, we employ two reference trajectories: 3D lemniscate \eqref{target_1} and 3D circle \eqref{target_2}.
 \begin{align}
    r_1(t) &= (\R\sin(\frac{\pi t}{5}),\R\sin(\frac{2\pi t}{5}),\R\sin(\frac{\pi t}{10}))^T, \label{target_1}\\
    r_2(t) &= (\R\cos(\frac{2\pi t}{5}),\R\sin(\frac{2\pi t}{5}),\R\sin(\frac{2\pi t}{5}))^T. \label{target_2}
 \end{align}
The trajectory period is defined as the duration required for the quadrotor to return to its starting position. The tracking test is conducted by following a complete cycle of each trajectory. Since the quadrotor starts from the origin, the evaluation of tracking performance is performed over the time interval $t\in [0,\T]$ for the 3D lemniscate trajectory and $t\in [2,\T+2]$ for the 3D circular trajectory. In the case of the 3D circle, the initial 2 seconds are allocated for the quadrotor to approach the trajectory, ensuring a fair assessment of its tracking capability.
 The highly accurate quadrotor tracking control method \cite{folk2023rotorpy} based on a nominal model is employed as Nominal in table \ref{tab:tracking}.

 We evaluated the tracking performance using different predictive models: TCN$_{\text{A}}$ which is a best prediction model of TCN, and DSSMPC$_{\text{A}}$, DSSMPC$_{\text{C}}$, and DSSMPC${_\text{F}}$, corresponding to the worst prediction model (Case A), the best prediction model in terms of position accuracy (Case C), and the best prediction model for full-state prediction (Case F), respectively. The results presented in Table \ref{tab:tracking} demonstrate that all the cases of DSSMPC exhibit improved tracking performance compared to the nominal model and TCN$_{\text{A}}$. Notably, DSSMPC${_\text{C}}$ achieves the lowest RMSE for both the 3D lemniscate (as illustrated in Fig. \ref{fig:sim}) and 3D circular trajectories, suggesting that optimizing the predictive model for position accuracy yields the most effective tracking performance due to large $\omega_{pos}$. Additionally, DSSMPC$_{\text{F}}$ also demonstrates competitive results, particularly in full-state tracking, indicating the potential benefit of incorporating broader state information into the predictive model.

\begin{table}[t!]
    \centering
    \caption{Tracking Performance Comparison with radius $\R$ for tracking time $\T$.}
    \begin{tabular}{c|ccc|c}
        \hline
        Model  & Trajectory  & $\R$ [m] & $\T$ [s]& RMSE [m]   \\  \hline\hline  
        \multirow{2}{*}{Nominal} & 3D Lemniscate    & 1  & 10 &    0.090 $\pm$ 0.005  \\ 
                             & 3D Circle        & 3  & 5 & 0.482 $\pm$ 0.010     \\\hline
        \multirow{2}{*}{TCN$_{\text   {A}}$} & 3D Lemniscate    & 1  & 10 &  0.130    $\pm$ 0.005  \\ 
                             & 3D Circle        & 3  & 5 & 0.456 $\pm$ 0.010     \\\hline
        \multirow{2}{*}{DSSMPC$_{\text{A}}$} & 3D Lemniscate    & 1  & 10 &   \textbf{0.087} $\pm$ 0.005   \\ 
                             & 3D Circle        & 3  & 5 &  \textbf{0.453 }$\pm$ 0.010    \\\hline
        \multirow{2}{*}{DSSMPC$_{\text{C}}$} & 3D Lemniscate & 1  & 10 &  \textbf{0.084} $\pm$ 0.010       \\
                              & 3D Circle       & 3  & 5 & \textbf{0.446 }$\pm$ 0.005           \\\hline
        \multirow{2}{*}{DSSMPC$_{\text{F}}$} & 3D Lemniscate   & 1  & 10 & \textbf{0.086} $\pm$ 0.005        \\ 
                              & 3D Circle       & 3  & 5 &  \textbf{0.449 }$\pm$ 0.010        \\\hline                
    \end{tabular} 
    \label{tab:tracking}
\end{table}

\section{Conclusion}
In this paper, a novel learning-based MPC framework, DSSMPC, using DSSMs, was proposed.
A DSSM-based prediction model was introduced to estimate the full state of quadrotor systems by effectively incorporating historical information. A comprehensive analysis of DSSMs from a control-theoretic perspective has been provided, focusing on timescale considerations, deep architectures, and sequence length. The proposed prediction model demonstrated high accuracy in both position estimation and full-state RMSE. Additionally, a detailed Python-based implementation was presented, as this study represents the first integration of DSSMs with MPC. The effectiveness of the proposed DSSMPC framework was validated in the high-fidelity quadrotor simulator \textit{RotorPy}, where it exhibits improved trajectory tracking performance.
Moreover, since the proposed framework relies on full-state prediction, it is not limited to quadrotors but can be readily extended to other robotic platforms (manipulators, legged robots, aerial swarm) that require accurate modeling of complex dynamics. Future research will focus on exploring incremental learning techniques to enhance robustness and performance in real-world deployment.


\bibliographystyle{ieeetr}
\bibliography{ref}

\end{document}

%% file: deflatex1.tex
\def\R{{\mathcal R}}

\def\T{{\mathcal T}}

\def\0{{\bf 0}}

\newcommand{\bitem}{\begin{itemize}}
\newcommand{\eitem}{\end{itemize}}
\newcommand{\btabular}{\begin{tabular}}
\newcommand{\etabular}{\end{tabular}}
\newcommand{\bcenter}{\begin{center}}
\newcommand{\ecenter}{\end{center}}
\newcommand{\be}{\begin{equation}}
\newcommand{\ee}{\end{equation}}
\newcommand{\bea}{\begin{eqnarray}}
\newcommand{\eea}{\end{eqnarray}}
\newcommand{\bean}{\begin{eqnarray*}}
\newcommand{\eean}{\end{eqnarray*}}
\newcommand{\ba}{\left[ \begin{array}}
\newcommand{\ea}{\\ \end{array} \right]}
\newcommand{\bear}{\begin{array}}
\newcommand{\eear}{\\ \end{array}}

\font\myownfont=cmr17 scaled \magstep5
\def\psfancypar#1#2{\def\biginitial#1{{\myownfont#1}}%
  \def\makeinitial#1{\setbox8\hbox{\strut\vbox to 1.3ex
    {\hbox{\biginitial#1}\vskip -4pc plus 3.5pc minus 3.5pc}}}%
  \makeinitial#1%
  \ifdim\parindent>1.3\wd8\dimen8=\parindent
     \else\dimen8=1.3\wd8\fi
  \hangindent=\dimen8\hangafter=-2
  \noindent
  \strut\hskip-1\dimen8\box8{\sc#2}}%

\newcounter{subequation}
\def\beasub{\addtocounter{equation}{+1}
\setcounter{subequation}{\value{equation}}
\setcounter{equation}{0}
\renewcommand{\theequation}{\arabic{subequation}\alph{equation}}
\begin{eqnarray}}
\def\eeasub{\end{eqnarray}
\setcounter{equation}{\value{subequation}}
\renewcommand{\theequation}{\arabic{equation}}}

%% file: ref.bib
@inproceedings{hemambaad,
  title={Mamba{AD}: Exploring State Space Models for Multi-class Unsupervised Anomaly Detection},
  author={He, Haoyang and others},
  booktitle={The Thirty-eighth Annual Conference on Neural Information Processing Systems}
}

@article{zhou2022film,
  title={Film: Frequency improved legendre memory model for long-term time series forecasting},
  author={Zhou, Tian and others},
  journal={Advances in neural information processing systems},
  volume={35},
  pages={12677--12690},
  year={2022}
}

@article{gu2022parameterization,
  title={On the parameterization and initialization of diagonal state space models},
  author={Gu, Albert and others},
  journal={Advances in Neural Information Processing Systems},
  volume={35},
  pages={35971--35983},
  year={2022}
}

@inproceedings{coulson2019data,
  title={Data-enabled predictive control: In the shallows of the {DeePC}},
  author={Coulson, Jeremy and others},
  booktitle={2019 18th European Control Conference (ECC)},
  pages={307--312},
  year={2019},
  organization={IEEE}
}

@article{berberich2020data,
  title={Data-driven model predictive control with stability and robustness guarantees},
  author={Berberich, Julian and others},
  journal={IEEE Trans. Autom. Control.},
  volume={66},
  number={4},
  pages={1702--1717},
  year={2020},
  publisher={IEEE}
}

@article{salzmann2023real,
  title={Real-time neural mpc: Deep learning model predictive control for quadrotors and agile robotic platforms},
  author={Salzmann, Tim and others},
  journal={IEEE Robot. Autom. Lett.},
  volume={8},
  number={4},
  pages={2397--2404},
  year={2023},
  publisher={IEEE}
}

@article{saviolo2022physics,
  title={Physics-inspired temporal learning of quadrotor dynamics for accurate model predictive trajectory tracking},
  author={Saviolo, Alessandro and others},
  journal={IEEE Robot. Autom. Lett.},
  volume={7},
  number={4},
  pages={10256--10263},
  year={2022},
  publisher={IEEE}
}

@article{willems2005note,
  title={A note on persistency of excitation},
  author={Willems, Jan C and others},
  journal={Syst. Control Lett.},
  volume={54},
  number={4},
  pages={325--329},
  year={2005},
  publisher={Elsevier}
}

@article{el2024real,
  title={Real-time deep learning-based model predictive control of a 3-dof biped robot leg},
  author={El-Hussieny, Haitham},
  journal={Scientific Reports},
  volume={14},
  number={1},
  pages={16243},
  year={2024},
  publisher={Nature Publishing Group UK London}
}

@article{chee2022knode,
  title={Knode-mpc: A knowledge-based data-driven predictive control framework for aerial robots},
  author={Chee, Kong Yao and others},
  journal={IEEE Robot. Autom. Lett.},
  volume={7},
  number={2},
  pages={2819--2826},
  year={2022},
  publisher={IEEE}
}

@article{qraitem2020bridging,
  title={Bridging the gap: Machine learning to resolve improperly modeled dynamics},
  author={Qraitem, Maan and others},
  journal={Physica D: Nonlinear Phenomena},
  volume={414},
  pages={132736},
  year={2020},
  publisher={Elsevier}
}

@article{gu2021combining,
  title={Combining recurrent, convolutional, and continuous-time models with linear state space layers},
  author={Gu, Albert and others},
  journal={Advances in neural information processing systems},
  volume={34},
  pages={572--585},
  year={2021}
}

@inproceedings{smith2022simplified,
  title={Simplified state space layers for sequence modeling},
  author={Smith, Jimmy TH and others},
  booktitle={The Eleventh International Conference on Learning Representations},
  year={2022}
}

@article{folk2023rotorpy,
  title={{RotorPy}: A Python-based Multirotor Simulator with Aerodynamics for Education and Research},
  author={Folk, Spencer and others},
  journal={arXiv preprint arXiv:2306.04485},
  year={2023}
}

@inproceedings{tay2020long,
  title={Long range arena: A benchmark for efficient transformers},
  author={Tay, Yi and others},
  booktitle={International Conference on Learning Representations},
  year={2020}
}

@article{warden2018speech,
  title={Speech commands: A dataset for limited-vocabulary speech recognition},
  author={Warden, Pete},
  journal={CoRR},
  year={2018}
}

@inproceedings{gu2022train,
  title={How to train your hippo: State space models with generalized orthogonal basis projections},
  author={Gu, Albert and others},
  booktitle={International Conference on Learning Representations},
  year={2022}
}

@article{bonassi2024structured,
  title={Structured state-space models are deep {W}iener models},
  author={Bonassi, Fabio and others},
  journal={IFAC-PapersOnLine},
  volume={58},
  number={15},
  pages={247--252},
  year={2024},
  publisher={Elsevier}
}

@article{wills2012generalised,
  title={Generalised {H}ammerstein--{W}iener system estimation and a benchmark application},
  author={Wills, Adrian and Ninness, Brett},
  journal={Control Eng. Pract.},
  volume={20},
  number={11},
  pages={1097--1108},
  year={2012},
  publisher={Elsevier}
}

@article{chen1997identifying,
  title={Identifying chaotic systems via a {W}iener-type cascade model},
  author={Chen, Guanrong and others},
  journal={IEEE Contr. Syst. Mag.},
  volume={17},
  number={5},
  pages={29--36},
  year={1997},
  publisher={IEEE}
}

@article{hunter1986identification,
  title={The identification of nonlinear biological systems: {W}iener and {H}ammerstein cascade models},
  author={Hunter, Ian W and Korenberg, Michael J},
  journal={Biological cybernetics},
  volume={55},
  number={2},
  pages={135--144},
  year={1986},
  publisher={Springer}
}

@article{wang2024state,
  title={State space model: a magical tool for state prediction in Nonlinear systems},
  author={Wang, Qifan and others},
  journal={Nonlinear Dynamics},
  pages={1--27},
  year={2024},
  publisher={Springer}
}

@article{gwak2024layer,
  title={Layer-Adaptive State Pruning for Deep State Space Models},
  author={Gwak, Minseon and others},
  journal={Advances in Neural Information Processing Systems},
  volume={37},
  pages={10613--10645},
  year={2024}
}

@article{krinner2025accelerating,
  title={Accelerating Model-Based Reinforcement Learning with State-Space World Models},
  author={Krinner, Maria and others},
  journal={arXiv preprint arXiv:2502.20168},
  year={2025}
}

@software{jax2018github,
  author = {James Bradbury and others},
  title = {{JAX}: composable transformations of {P}ython+{N}um{P}y programs},
  url = {http://github.com/jax-ml/jax},
  version = {0.3.13},
  year = {2018},
}

@inproceedings{salzmann2024learning,
  title={Learning for casadi: Data-driven models in numerical optimization},
  author={Salzmann, Tim and others},
  booktitle={6th Annual Learning for Dynamics \& Control Conference},
  pages={541--553},
  year={2024},
  organization={PMLR}
}

@article{andersson2019casadi,
  title={{CasADi}: a software framework for nonlinear optimization and optimal control},
  author={Andersson, Joel AE and others},
  journal={Math. Program. Comput.},
  volume={11},
  pages={1--36},
  year={2019},
  publisher={Springer}
}

@article{paszke2019pytorch,
  title={Pytorch: An imperative style, high-performance deep learning library},
  author={Paszke, A},
  journal={arXiv preprint arXiv:1912.01703},
  year={2019}
}

@article{gu2023mamba,
  title={Mamba: Linear-time sequence modeling with selective state spaces},
  author={Gu, Albert and Dao, Tri},
  journal={arXiv preprint arXiv:2312.00752},
  year={2023}
}

@article{alonso2024state,
  title={State space models as foundation models: A control theoretic overview},
  author={Alonso, Carmen Amo and others},
  journal={arXiv preprint arXiv:2403.16899},
  year={2024}
}

@article{zhu2024mpc,
  title={MPC-based lateral motion control for autonomous vehicles through serially cascaded discretization method considering path preview},
  author={Zhu, Guozhu and others},
  journal={Int. J. Control Autom. Syst.},
  volume={22},
  number={5},
  pages={1666--1679},
  year={2024},
  publisher={Springer}
}

@inproceedings{srour2024experimental,
  title={Experimental validation of sensitivity-aware trajectory planning for a quadrotor uav under parametric uncertainty},
  author={Srour, Ali and Marcellini, Salvatore and Belvedere, Tommaso and Cognetti, Marco and Franchi, Antonio and Giordano, Paolo Robuffo},
  booktitle={ICUAS 2024-International Conference on Unmanned Aircraft Systems},
  pages={572--578},
  year={2024}
}

@inproceedings{giernacki2017crazyflie,
  title={Crazyflie 2.0 quadrotor as a platform for research and education in robotics and control engineering},
  author={Giernacki and others},
  booktitle={2017 22nd international conference on methods and models in automation and robotics (MMAR)},
  pages={37--42},
  year={2017},
  organization={IEEE}
}
